\documentclass[pre,aps,twocolumn]{revtex4}

\usepackage{graphicx}
\usepackage{amsmath,empheq}
\usepackage{amssymb}
\usepackage{ifthen}
\usepackage{booktabs}
\usepackage{bm}
\usepackage{enumitem}

\usepackage{dcolumn}
\usepackage{color}

\newcommand{\bb}{\begin{equation}}
\newcommand{\ee}{\end{equation}}
\newcommand{\ba}{\begin{eqnarray*}}
\newcommand{\ea}{\end{eqnarray*}}

\newcounter{subfigcount}
\newcounter{figcount}
\newcommand{\subfloat}[3]{%
{\ifnum\thefigure=\thefigcount\stepcounter{subfigcount}%
\else\setcounter{figcount}{\thefigure}\setcounter{subfigcount}{1}\fi%
}%
\noindent%
\begin{minipage}[b]{#1}%
  \centering%
  {#3}\\[0pt]%
  (\alph{subfigcount})~#2%
\end{minipage}}%

\newcommand{\subfloatflex}[2]{%
{\ifnum\thefigure=\thefigcount\stepcounter{subfigcount}
\else\setcounter{figcount}{\thefigure}\setcounter{subfigcount}{1}\fi%
}%
\noindent%
\begin{minipage}[b]{\widthof{#2}}%
  \centering%
  {#2}\\[0pt]%
  (\alph{subfigcount})~#1%
\end{minipage}}%

\makeatletter
\def\@frameeq#1{%
  \framebox{$\,\displaystyle#1\hbox{\vrule height 2.4ex depth 1.4ex width 0pt}\,$}}
\newcommand\Equation[1]{$$\refstepcounter{equation}%
  \@frameeq{#1}%
  \eqno \hbox{\@eqnnum}$$\@ignoretrue\ignorespaces}
\newcommand\Displaystyle[1]{$$\@frameeq{#1}$$\@ignoretrue\ignorespaces}
\makeatother

\begin{document}

\title{Finite-size capillarity and bridge stability in patterned slits with laterally shifted walls}

\author{Alexandr \surname{Malijevsk\'y}}
\affiliation{The Czech Academy of Sciences, Institute of Chemical Process Fundamentals,  Department of Molecular Modelling, 165 02 Prague, Czech
        Republic;}
\affiliation{Department of Physical Chemistry, University of Chemical Technology Prague, 166 28 Prague, Czech Republic}


\begin{abstract}
We study liquid-gas bridging transitions in slit pores formed by two parallel, chemically patterned walls that are laterally shifted relative to one another. The  shift generates two distinct bridge morphologies, distinguished by whether both ends of each meniscus are pinned at patch edges or one end is free and meets the wall at the Young contact angle. Starting from interfacial geometry and free-energy minimization, we derive generalized Kelvin equations for both bridge morphologies and determine their existence boundaries. Stable bridging terminates at an upper triple-point boundary where the gas-like, bridged, and liquid-like states coexist at bulk saturation. For nonzero  shift, the fully pinned branch also possesses a lower existence boundary controlled either by the endpoint of the physically admissible solution interval or by a saddle-node bifurcation. We determine the continuous crossover between the two bridge morphologies and show that, for contact angles below $\pi/4$, its nonmonotonicity produces shift-induced reentrant sequences.  Exact asymptotic results are obtained for the edge contact angle and transition pressure near the triple-point boundary and in the narrow-slit limit, where the homogeneous-slit Kelvin result is recovered to leading order.
\end{abstract}

\maketitle

\section{Introduction}

Capillary condensation is one of the most direct manifestations of the influence of confinement on fluid phase behaviour~\cite{Gelb2000,Rowlinson2002,Binder2003,Binder2008,Henderson2009,Saam2009,Bonn2009}. Consider a fluid confined between two parallel walls separated by a distance $L$. At a fixed subcritical temperature, the gas-like and liquid-like capillary phases coexist at a pressure $p_K(L)$ that is generally shifted from the bulk saturation pressure $p_{\rm sat}$. Within macroscopic capillarity, the pressure shift $\delta p_K=p_{\rm sat}-p_K$ is given by the Kelvin equation~\cite{Thomson1871,Gregg}
\begin{equation}
	\delta p_K=\frac{2\gamma\cos\theta}{L},
	\label{kelvin_slit}
\end{equation}
where $\gamma$ is the liquid--gas surface tension and $\theta$ is the Young contact angle. For $\theta<\pi/2$, the  pressure shift is positive and the transition corresponds to capillary condensation below bulk saturation; for $\theta>\pi/2$, the  pressure shift is negative and the analogous transition is capillary evaporation above saturation. Despite its macroscopic origin, Eq.~\eqref{kelvin_slit} remains remarkably accurate down to slit widths of only a few tens of molecular diameters~\cite{Evans1990,Yang2020}.

The simple structure of Eq.~\eqref{kelvin_slit} also reveals that it contains only one geometric length scale, $L$, reflecting the assumption that the confining walls are effectively infinite in the directions parallel to their surfaces. The system is therefore translationally invariant along the slit, so that, at the coexistence pressure $p_K(L)$, a meniscus separating gas-like and liquid-like domains is delocalized and may be translated without any free-energy cost. Its position is arbitrary, whereas its shape is fixed by the requirement that it meets both walls at the Young contact angle $\theta$. The geometry of the meniscus gives $L=2R\cos\theta$, which, together with the Laplace relation $\delta p_K=\gamma/R$, immediately recovers Eq.~\eqref{kelvin_slit}.

However, once the meniscus is constrained by the finite lateral extent of a wall or a chemical domain, this assumption ceases to apply. Consider, for example, a slit of finite length $H$, but still of macroscopic depth. The condensed capillary phase is then bounded by two menisci pinned at the wall edges, where they meet the walls at an \emph{edge contact angle} $\theta_e$, rather than at the Young angle. The corresponding pressure shift is~\cite{Malijevsky2017a,Malijevsky2021a}
\begin{equation}
	\delta p=\frac{2\gamma\cos\theta_e}{L},
	\label{kelvin_fs}
\end{equation}
where $\theta_e$ is determined implicitly by
\begin{equation}
	\cos\theta=\cos\theta_e+\frac{L}{2H}\left[\sin\theta_e+\sec\theta_e\left(\frac{\pi}{2}-\theta_e\right)\right].
	\label{thetae_fs}
\end{equation}
Thus, the modified Kelvin equation~\eqref{kelvin_fs} is formally identical to the classical result~\eqref{kelvin_slit}, with the Young contact angle $\theta$ replaced by the edge contact angle $\theta_e$. Unlike $\theta$, however, $\theta_e$ is not an intrinsic property of the wall-fluid interaction, but a geometry-dependent equilibrium angle specified by the aspect ratio $L/H$. Equations~\eqref{kelvin_fs} and \eqref{thetae_fs} also imply that capillary condensation can occur only when $H\geq L\sec\theta$; for shorter slits, it is preempted by bulk condensation. More generally, the presence of edges permits pinned and partially pinned meniscus morphologies, together with associated depinning transitions, that are absent from the ideal infinite slit~\cite{Malijevsky2021,Malijevsky2021a,Janek2025}. Chemical heterogeneity is also a classical source of contact-line pinning and contact-angle hysteresis \cite{Joanny1984}.

Chemically patterned confinements provide a natural realization of this finite-size capillary problem. If relatively wettable stripes are embedded in a less wettable background and placed opposite one another, liquid may condense locally between the stripes before the entire slit fills. The bridge is bounded by menisci pinned at the chemical boundaries, and its formation is governed by the same finite-size balance as condensation in a slit of lateral length equal to the stripe width. This mechanism has been studied for isolated stripes and for periodically patterned walls~\cite{degennes83, Chmiel1994, Rocken1996, Roecken1998, Valencia2001, Laska2020, Laska2021}, while capillary bridges between chemically distinguished domains have also been created experimentally and investigated at nanometre separations~\cite{Broesch2012,Bruschi2017,Tang2020}. 

For periodically patterned walls, global condensation is described macroscopically by the Kelvin-Cassie equation~\cite{Laska2021}
\begin{equation}
	\delta p_{\rm C}=\frac{2\gamma\cos\theta_C}{L},
	\label{kelvin_gl}
\end{equation}
where the effective Cassie angle satisfies~\cite{Cassie1948}
\begin{equation}
	\cos\theta_C=f\cos\theta+(1-f)\cos\widetilde{\theta}.
	\label{cassie}
\end{equation}
Here, $f$ is the area fraction occupied by the more wettable material, while $\theta$ and $\widetilde{\theta}$ are the Young contact angles of the two surface components. A relative shift of the walls leaves the area fractions, the Cassie angle, and hence the condition for global condensation unchanged. It does, however, change which parts of the opposing patches face one another and therefore modifies the geometry of the liquid bridges. This raises several natural questions. Does a lateral displacement generate additional bridge morphologies and transitions between them? How does it modify the phase boundaries and the stability limits of the corresponding states? Can the resulting phase behaviour be described analytically, so that its dependence on the slit width, displacement, patch size, and wettability can be determined explicitly?

\begin{figure}[bht]
	\includegraphics[width=0.9\linewidth]{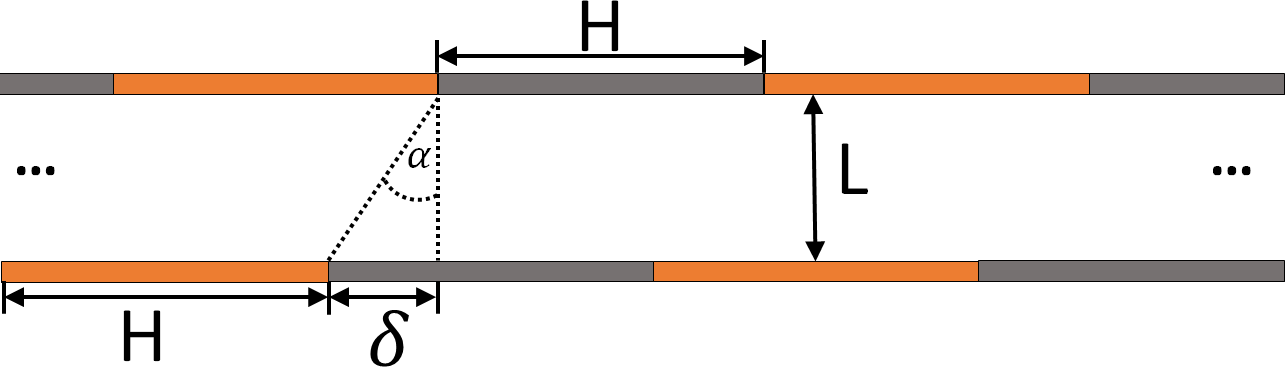}%
	\caption{Schematic representation of the periodically patterned slit geometry with the confining walls laterally shifted
		by a distance $\delta$, equivalently characterized by an overhang angle $\alpha$. The slit width is $L$, while the periodically
		alternating surface patches on each wall have equal lateral extent $H$. The walls are assumed to be macroscopically deep,
		so that translational invariance is assumed in the direction perpendicular to the plane of the figure.}
	\label{schemes}
\end{figure}

To address these questions, we consider the periodically patterned slit whose cross-section is shown schematically in Fig.~\ref{schemes}. The walls remain parallel and are displaced laterally by a distance $\delta$, which we refer to as the  lateral shift (or, simply the shift). Each wall consists of alternating patches of equal width $H$.  Hereafter, we consider the neutral model, in which the two materials have competing wettabilities satisfying
\begin{equation}
	\cos\widetilde{\theta}=-\cos\theta,
\end{equation}
or equivalently $\widetilde{\theta}=\pi-\theta$. The Cassie angle is then $\theta_C=\pi/2$, so that global condensation occurs at bulk saturation independently of $\delta$.

We focus on this neutral case for several reasons. First, it substantially reduces the parameter space while retaining the essential competition between wetting and nonwetting surface domains. Second, it may be viewed as the direct analogue of a symmetric $+/-$ Ising-type strip, in which the two surface preferences compensate on average. Finally, and perhaps most importantly, the boundary at which local bridging is preempted by global condensation is reached at $\delta p=0$, so that the limiting menisci are planar and the corresponding triple-point line can be obtained in a particularly transparent analytic form. The generalization to unequal patch widths and arbitrary contact angles is discussed in Sec.~V.

We use the patch width $H$ as the natural length scale, so that the macroscopic phase behaviour is governed by the two dimensionless  geometric parameters $L/H$ and $\delta/H$,  together with the contact angle $\theta$.  This parametrization allows us to specify explicitly how the phase behaviour depends on the confinement aspect ratio, the  shift, and the wall wettability. Equivalently, at the macroscopic level, the local bridging problem may be viewed as condensation in a finite slit whose opposing walls are  laterally shifted. Related finite-size condensation morphologies have recently been classified for asymmetric slits formed by parallel walls of unequal length \cite{Malijevsky2025_bridge}.

The purpose of the present work is to develop a systematic macroscopic theory of finite-size bridging transitions in   patterned slits with laterally shifted walls. Starting from interfacial geometry and free-energy minimisation, we derive generalized Kelvin equations for fully and partially pinned bridges. We determine the upper triple-point boundary of the bridging domain, where the gas-like, bridged, and liquid-like states coexist at bulk saturation, and the lower existence boundary of the fully pinned branch, which is controlled either by the endpoint of the physically admissible solution interval or by a saddle-node bifurcation. We further derive exact asymptotic results near the triple-point boundary and in the narrow-slit limit, determine the continuous crossover between the two bridge morphologies, and identify the conditions for  shift-induced reentrant behaviour. A preliminary account of some aspects of this phase behaviour has been presented in a related Letter \cite{letter}.

The paper is organized as follows. In Sec.~II, we derive the generalized Kelvin equations for the fully pinned and partially pinned bridge morphologies. In Sec.~III, we determine their existence boundaries and limiting behaviour, including the triple-point boundary, its asymptotic approach, the lower existence boundary of the fully pinned branch, and the narrow-slit limit of the partially pinned branch. In Sec. IV, we determine the crossover between the two morphologies, construct the resulting phase diagrams, including the conditions for reentrant behaviour,  and derive the lateral solvation force associated with the relative wall shift. Section~V summarises the results and discusses their broader implications. Details of the narrow-slit analysis and the threshold contact angle for reentrance are given in the Appendices.

\section{Two bridge morphologies in  laterally shifted slits}

In this section, we show that a lateral shift between the patterned walls gives rise to two distinct bridge morphologies and derive the corresponding generalized Kelvin equations. We first consider the fully pinned type-I morphology and then derive the description of the partially pinned type-II morphology.

\begin{figure}[bht]
    \includegraphics[width=\linewidth]{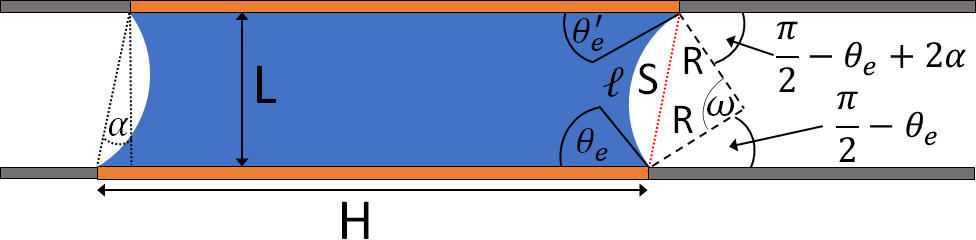}%
\caption{Scheme of a type-I bridge in a nanopatterned slit of width $L$, where the confining walls are laterally shifted by a distance $\delta$. The
sketch shows a single liquid bridge connecting adjacent, more wettable patches of width $H$. The boundaries of the bridge are formed by two symmetric
menisci pinned at the edges of the patches, meeting the walls at the contact angles $\theta_e$ and $\theta_e'=\theta_e-2\alpha$. Each meniscus has
Laplace radius $R$ and length $\ell$, and encloses a circular-segment area $S$ with respect to the (red dashed) line connecting the adjacent edges. }
\label{scheme_bridge1}
\end{figure}

\subsection{Type-I bridging}

The geometry of a type-I bridge is shown in Fig.~\ref{scheme_bridge1}. The liquid bridge connecting the walls, shown in blue, is separated from the surrounding gas by two symmetrical menisci of Laplace radius $R=\gamma/\delta p$, where $\delta p=p_g-p_l$ denotes the pressure difference between the gas and liquid phases. The lateral displacement may equivalently be parametrised by the overhang angle $\alpha$, defined by
$\tan\alpha=\delta/L$.
Each meniscus is pinned at the edges of the more wettable patches and meets the walls at the edge contact angles $\theta_e$ and $\theta_e'$ (see Fig.~2), which are related by $\theta_e'=\theta_e-2\alpha$.

It follows directly that the angle $\omega$ subtended at the centre of meniscus curvature by the two radii joining it to the pinning points is
\begin{equation}
\omega=\pi-2\theta_e+2\alpha\,. \label{omega}
\end{equation}
Furthermore, projecting the dashed lines vertically yields
\begin{equation}
R\sin\!\left(\frac{\pi}{2}-\theta_e\right)+R\sin\!\left(\frac{\pi}{2}-\theta_e+2\alpha\right)=L\,,
\end{equation}
which can be rewritten as
\begin{equation}
\cos(\theta_e-\alpha)\cos\alpha=\frac{L}{2R}\,, \label{geom}
\end{equation}
where we have used $\cos\alpha=L/\sqrt{L^2+\delta^2}$.

Equation~(\ref{geom}) is a purely geometrical constraint satisfied by any stable or metastable type-I bridge.  The value of $\theta_e$ at the first-order bridging transition follows from the equality of the grand potentials of the gas-like and bridged states. Per unit depth perpendicular to the plane of Fig.~2, this free-energy balance is
\begin{equation}
\delta p(HL-2S)+2\gamma\ell-2\gamma H\cos\theta=0\,. \label{free_en}
\end{equation}
Here, the first term represents the free-energy cost associated with the presence of metastable liquid, where $S$ is the area enclosed by the
meniscus (see Fig.~\ref{scheme_bridge1}). The second term accounts for the surface free energy due to the pair of menisci, each of length $\ell$,
while the final term reflects the free-energy gain arising from the contact of the liquid bridge with the wettable patches of length $H$.

Using Eq.~(\ref{omega}) and introducing the shorthand $\phi\equiv\theta_e-\alpha$, the geometrical characteristics of the meniscus can be written as
\begin{equation}
\ell=R(\pi-2\phi)\,, \label{ell}
\end{equation}
and
\begin{equation}
S=\frac{R\ell}{2}-\frac{R^2\sin 2\phi}{2}\,. \label{S}
\end{equation}
Substituting Eqs.~(\ref{ell}) and (\ref{S}) into Eq.~(\ref{free_en}) yields a transcendental equation for $\phi$,
\begin{equation}
\cos\theta=\cos\phi\cos\alpha+\frac{L\sec\alpha}{2H} \left[\sin\phi+\sec\phi\left(\frac{\pi}{2}-\phi\right)\right]\,, \label{thetae}
\end{equation}
which determines $\phi$ and hence the edge contact angle $\theta_e=\phi+\alpha$ at the type-I bridging transition. Substituting this result into Eq.~(\ref{geom}), we obtain
\begin{equation}
\delta p=\frac{2\gamma\cos\phi\cos\alpha}{L}\,, \label{kelvin1}
\end{equation}
which is the generalized Kelvin equation for type-I bridging. In the aligned limit, $\delta=0$ and hence $\alpha=0$, Eqs.~(\ref{thetae}) and
(\ref{kelvin1}) recover the corresponding finite-slit relations [Eqs.~(\ref{kelvin_fs}) and (\ref{thetae_fs})].

\begin{figure}[bht]
	\includegraphics[width=\linewidth]{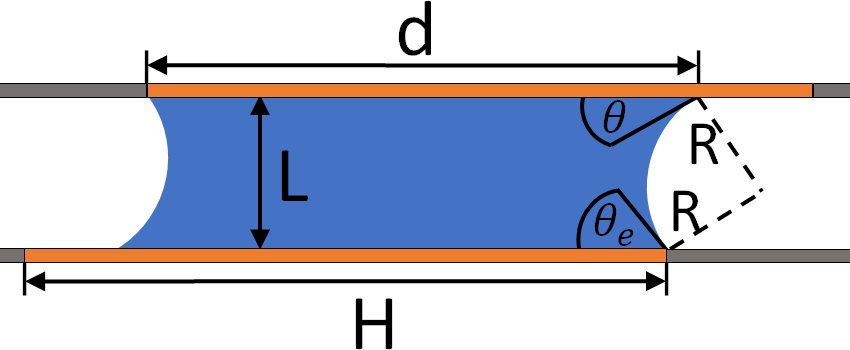}%
\caption{Scheme of a type-II bridge in a patterned slit of width $L$, with the confining walls laterally displaced by a distance $\delta$. The liquid bridge connects two laterally shifted wettable patches of width $H$ and is bounded by two symmetry-related menisci of Laplace radius $R$. One end of each meniscus is pinned at a patch edge and meets the wall at the edge contact angle $\theta_e$, whereas the other end is free and meets the opposing wall at the Young contact angle $\theta$. The bridge wets a length $d<H$ of each patch.}
	\label{fig:type2}
\end{figure}

\subsection{Type-II bridging}

The geometry of a type-II bridge is shown schematically in Fig.~\ref{fig:type2}. In contrast to type-I bridging, only one end of each meniscus is pinned at a patch edge, where it meets the wall at the edge contact angle $\theta_e$. The other end is free to move along the opposing wettable patch and meets the wall at the Young contact angle $\theta$. The two menisci have again the Laplace radius $R=\gamma/\delta p$ and 
projecting the dashed lines in Fig.~\ref{fig:type2}  onto the direction normal to the walls gives the geometrical constraint
\begin{equation}
	R(\cos\theta_e+\cos\theta)=L.
	\label{eq:type2_geometry}
\end{equation}
The liquid bridge wets only a part of each wettable patch of a length 
\begin{equation}
	d=H-\delta+L\tan\left(\frac{\theta_e-\theta}{2}\right).
	\label{eq:type2_d}
\end{equation}

 The free-energy balance between the gas-like and bridged states dictates that
\begin{equation}
	\delta p(dL-2S)+2\gamma\ell-2\gamma d\cos\theta=0.
	\label{eq:type2_balance}
\end{equation}
The three terms have the same interpretation as in Eq.~\eqref{free_en}, with the fully wetted length $H$ replaced by $d$. The arc length of each meniscus and the corresponding circular-segment area are
\begin{equation}
	\ell=R(\pi-\theta-\theta_e)
	\label{eq:type2_length}
\end{equation}
and
\begin{equation}
	S=\frac{R\ell}{2}-\frac{R^2}{2}\sin(\theta+\theta_e),
	\label{eq:type2_area}
\end{equation}
respectively.

Combining Eqs.~\eqref{eq:type2_geometry}--\eqref{eq:type2_area} gives the generalized Kelvin equation for type-II bridging,
\begin{equation}
	\delta p=\frac{\gamma(\cos\theta+\cos\theta_e)}{L},
	\label{eq:type2_kelvin}
\end{equation}
where the edge contact angle is determined implicitly by
\begin{equation}
	\frac{d}{L}=\frac{\sin(\theta+\theta_e)+\pi-\theta-\theta_e}{\cos^2\theta-\cos^2\theta_e}.
	\label{eq:type2_angle}
\end{equation}
For specified $L$, $H$, $\delta$, and $\theta$, Eq.~\eqref{eq:type2_angle} determines $\theta_e$, after which Eq.~\eqref{eq:type2_kelvin} gives the bridging transition pressure. Note that Eq.~\eqref{eq:type2_kelvin} has the same formal structure as the Kelvin equation for an infinite slit formed by two dissimilar walls with contact angles $\theta$ and $\theta_e$ \cite{Parry1992, Ferrenberg1998, Binder2003, Malijevsky2016}. Here, however, $\theta_e$ is not an intrinsic Young contact angle of either wall, but a geometry-dependent edge contact angle.

\section{Boundaries and limiting behaviour of the bridging states}

\subsection{Upper boundary for bridging transitions}

Since the neutral patterned slit has Cassie angle $\theta_c=\pi/2$, global capillary condensation occurs at bulk saturation, $\delta p=0$, independently of the  shift. A bridging transition is therefore thermodynamically stable only when it occurs on the gas side of saturation, $\delta p\geq0$. The upper boundary of the bridging domain consequently coincides with the saturation line $\delta p=0$, which also forms the locus of triple points where the gas-like, bridged, and liquid-like states coexist.

This boundary imposes a constraint on the system parameters for which bridging transitions are possible. Consider first type-I bridging. According to Eq.~\eqref{kelvin1}, $\delta p=0$ requires $\cos\phi=0$, and hence $\phi=\pi/2$. Substitution into Eq.~\eqref{thetae} determines the maximal slit width
\begin{equation}
	L_1^*(\delta)=\sqrt{H^2\cos^2\theta-\delta^2},
	\label{eq:type1_triple}
\end{equation}
for which type-I bridging is not preempted by global condensation. At this boundary, the two edge contact angles are
\begin{equation}
	\theta_e^*=\frac{\pi}{2}+\alpha,
	\qquad
	\theta_e^{\prime *}=\frac{\pi}{2}-\alpha,
\end{equation}
with type-I bridging remaining admissible as long as $\theta_e^{\prime *}\geq\theta$. The limiting condition $\theta_e^{\prime *}=\theta$ corresponds to $\alpha=\pi/2-\theta$ and determines the endpoint of the type-I branch.

We now turn to the type-II branch. Equation~\eqref{eq:type2_kelvin} shows that $\delta p=0$ requires $\theta_e^*=\pi-\theta$, in which case the menisci are planar, with length $\ell=L\csc\theta$. Together with the free-energy balance, which at saturation reduces to $\ell=d\cos\theta$, this gives
\[
d=\frac{L}{\sin\theta\cos\theta}.
\]
Combining this result with Eq.~\eqref{eq:type2_d} gives the upper slit-width limit for type-II bridging,
\begin{equation}
	L_2^*(\delta)=(H-\delta)\cot\theta,
	\label{eq:type2_triple}
\end{equation}
with $d\leq H$.

The two branches meet when the free end of the type-II meniscus reaches the patch edge, $d=H$, or equivalently when $\theta_e^{\prime *}=\theta$. The coordinates of this point, $(\delta_\times^*,L_\times^*)$, are
\begin{equation}
	\delta_\times^*=H\cos^2\theta,
	\qquad
	L_\times^*=H\sin\theta\cos\theta.
	\label{eq:triple_intersection}
\end{equation}
Thus, for $0<\theta<\pi/2$, the complete upper boundary, which is also the triple-point line, is
\begin{equation}
	L^*(\delta)=
	\begin{cases}
		\sqrt{H^2\cos^2\theta-\delta^2}, & 0\leq\delta\leq H\cos^2\theta,\\[1ex]
		(H-\delta)\cot\theta, & H\cos^2\theta\leq\delta\leq H.
	\end{cases}
	\label{eq:complete_triple_line}
\end{equation}
The first branch is circular and corresponds to type-I bridging, whereas the second is linear and corresponds to type-II bridging. They join smoothly at $(\delta_\times^*,L_\times^*)$, with the common slope $-\cot\theta$. The maximal slit width permitting bridging is $L^*(0)=H\cos\theta$, while the boundary terminates at $(\delta,L)=(H,0)$. For complete wetting, $\theta=0$, the type-II saturation branch is absent and the boundary reduces to
$L^*(\delta)=\sqrt{H^2-\delta^2}$
over the full  shift interval $0\leq\delta\leq H$.

The region $L<L^*(\delta)$ contains stable bridging transitions, whereas for $L>L^*(\delta)$ local bridging is preempted by global condensation. In the following subsection, we examine the asymptotic approach to this boundary.

\subsection{Asymptotic approach to the triple-point boundary}

 We now determine how the edge contact angles and the transition pressure approach their limiting values from the bridging domain. Since the triple-point line consists of type-I and type-II branches, the two cases are considered separately.

\subsubsection{Type-I branch}

For type-I bridging, it is convenient to introduce
$D\equiv\sqrt{L^2+\delta^2}$ and
$x\equiv\cos\phi$,
and rewrite Eq.~\eqref{thetae} as
\begin{equation}
	\frac{L}{D}x+\frac{D}{2H}F(x)=\cos\theta,
	\label{eq:type1_x}
\end{equation}
where
\begin{equation}
	F(x)\equiv\sqrt{1-x^2}+\frac{\sin^{-1}x}{x}.
	\label{eq:F_x}
\end{equation}
The triple-point boundary corresponds to $x=0$ and $D=H\cos\theta$. Since
$F(x)=2-\frac{x^2}{3}+{\cal{O}}(x^4)$,
linearization of Eq.~\eqref{eq:type1_x} about $x=0$ gives
\begin{equation}
	x\simeq\frac{D}{L}\left(\cos\theta-\frac{D}{H}\right).
	\label{eq:type1_linearized}
\end{equation}

\begin{enumerate}[label=(\alph*)]
	
	\item $\boldsymbol{L\to L_1^*(\delta)^-}$
	
	We first approach the type-I triple-point branch by varying $L$ at fixed $\delta$. Writing
$L=L_1^*+\Delta L$
	and expanding $D(L)$ about $L=L_1^*$ yields
	\begin{equation}
		\cos\theta-\frac{D}{H}=
		-\frac{L_1^*}{H^2\cos\theta}\Delta L
		+{\cal{O}}(\Delta L^2).
		\label{eq:type1_bracket_L_expansion}
	\end{equation}
	Furthermore, using $D/L \approx H\cos\theta/L_1^*$ it follows
	upon substitution into Eq.~\eqref{eq:type1_linearized} 
	\begin{equation}
		x(L)\sim\frac{L_1^*-L}{H},
		\qquad
		L\to L_1^{*-}
		\label{eq:type1_L_asymptotic}
	\end{equation}
and hence
	\begin{equation}
		\phi
		\sim \frac{\pi}{2}-
		\frac{L_1^*-L}{H}.
		\label{eq:type1_phi_L_asymptotic}
	\end{equation}
 Finally, using $\delta p=2\gamma x/D$ and $D\to H\cos\theta$, we obtain
	\begin{equation}
		\delta p
		\sim
		\frac{2\gamma}{H^2\cos\theta}(L_1^*-L),
		\qquad
		L\to L_1^{*-},
		\label{eq:type1_pressure_L}
	\end{equation}
	 vanishing linearly with an amplitude independent of the shift.

	\item $\boldsymbol{\delta\to\delta_1^*(L)^-}$
	
	We next approach the same triple-point branch by varying $\delta$ at fixed $L$. Writing $\delta=\delta_1^*+\Delta\delta$ with 
	$\delta_1^*(L)=\sqrt{H^2\cos^2\theta-L^2}$,
	we expand $D(\delta)=\sqrt{L^2+\delta^2}$ about $\delta=\delta_1^*$:
	\begin{equation}
		\begin{aligned}
			D(\delta)
			&=H\cos\theta+
			\frac{\delta_1^*}{H\cos\theta}\Delta\delta
			+{\cal{O}}(\Delta\delta^2).
		\end{aligned}
		\label{eq:type1_D_delta_expansion}
	\end{equation}
	from which it follows upon substituting into 
 Eq.~\eqref{eq:type1_linearized} 
	\begin{equation}
		x(\delta)
		\sim
		\frac{\delta_1^*}{HL}(\delta_1^*-\delta),
		\qquad
		\delta\to\delta_1^{*-}.
		\label{eq:type1_delta_asymptotic}
	\end{equation}
	The corresponding asymptotics are therefore
	\begin{equation}
	\phi
		\sim 	\frac{\pi}{2}
		-\frac{\delta_1^*}{HL}(\delta_1^*-\delta),
		\qquad
		\delta\to\delta_1^{*-}
		\label{eq:type1_phi_delta_asymptotic}
	\end{equation}
  and 
	\begin{equation}
		\delta p
		\sim
		\frac{2\gamma\delta_1^*}{H^2L\cos\theta}
		(\delta_1^*-\delta),
		\qquad
		\delta\to\delta_1^{*-}.
		\label{eq:type1_pressure_delta}
	\end{equation}
	The approach is again linear, although in this case the amplitude depends explicitly on the slit width, the contact angle, and the location of the triple-point boundary.
	
\end{enumerate}


\subsubsection{Type-II branch}

For type-II bridging  with $0<\theta<\pi/2$,  we introduce the small positive parameter $\epsilon=\pi-\theta-\theta_e$,
which vanishes upon approaching the type-II triple-point boundary $\theta_e^*=\pi-\theta$. For $\epsilon\to0$, the right hand side of Eq.~\eqref{eq:type2_angle} expands as
\begin{equation}
		\frac{\sin(\theta+\theta_e)+\pi-\theta-\theta_e}
		{\cos^2\theta-\cos^2\theta_e}
		=
		\frac{1-\cot(2\theta)\epsilon+{\cal{O}}(\epsilon^2)}{\sin\theta\cos\theta}
	\label{eq:type2_angular_expansion}
\end{equation}
while Eq.~\eqref{eq:type2_d} gives
\begin{equation}
	d=H-\delta+L\cot\theta-\frac{L}{2\sin^2\theta}\epsilon+{\cal{O}}(\epsilon^2).
	\label{eq:type2_d_expansion}
\end{equation}

\begin{enumerate}[label=(\alph*)]

\item $\boldsymbol{L\to L_2^*(\delta)^-}$

Substituting
Eqs.~\eqref{eq:type2_angular_expansion} and
\eqref{eq:type2_d_expansion} into Eq.~\eqref{eq:type2_angle}
gives, to first order in $\epsilon$, 
\begin{equation}
	\frac{H-\delta}{L}=
	\tan\theta+\frac{\epsilon}{2\cos^2\theta}
	+{\cal{O}}(\epsilon^2).
	\label{Hdelta}
\end{equation}
Since $H-\delta=L_2^*\tan\theta$, we obtain 
\begin{equation}
	\epsilon\sim
	\frac{2\sin\theta\cos\theta}{L_2^*}(L_2^*-L),
	\qquad
	L\to L_2^{*-}.
	\label{eq:type2_L_asymptotic}
\end{equation}
Since $\cos\theta+\cos\theta_e\sim\sin\theta\,\epsilon$, the transition pressure behaves as
\begin{equation}
	\delta p\sim
	\frac{2\gamma\sin^2\theta\cos\theta}{(L_2^*)^2}
	(L_2^*-L),
	\qquad
	L\to L_2^{*-}.
	\label{eq:type2_pressure_L}
\end{equation}

\item $\boldsymbol{\delta\to\delta_2^*(L)^-}$


The type-II saturation boundary at fixed slit width is located at
$\delta_2^*(L)=H-L\tan\theta$.
Approaching this boundary by increasing the shift and using  Eq.~\eqref{Hdelta} gives
\begin{equation}
	\epsilon\sim\frac{2\cos^2\theta}{L}(\delta_2^*-\delta),
	\qquad \delta\to\delta_2^{*-},
	\label{eq:type2_delta_asymptotic}
\end{equation}
and
\begin{equation}
	\delta p\sim\frac{2\gamma\sin\theta\cos^2\theta}{L^2}(\delta_2^*-\delta),
	\qquad \delta\to\delta_2^{*-}.
	\label{eq:type2_pressure_delta}
\end{equation}

\end{enumerate}

Thus,  the relevant angular deviations and the transition pressure exhibit linear asymptotic behaviour near the triple-point boundary for both types of bridging. At the crossover triple point, $(\delta_\times^*,L_\times^*)$, the pressure amplitudes obtained from the type-I and type-II expressions coincide, consistently with the smooth joining of the two saturation branches.

\begin{figure}[!htb]
	\includegraphics[width=\linewidth]{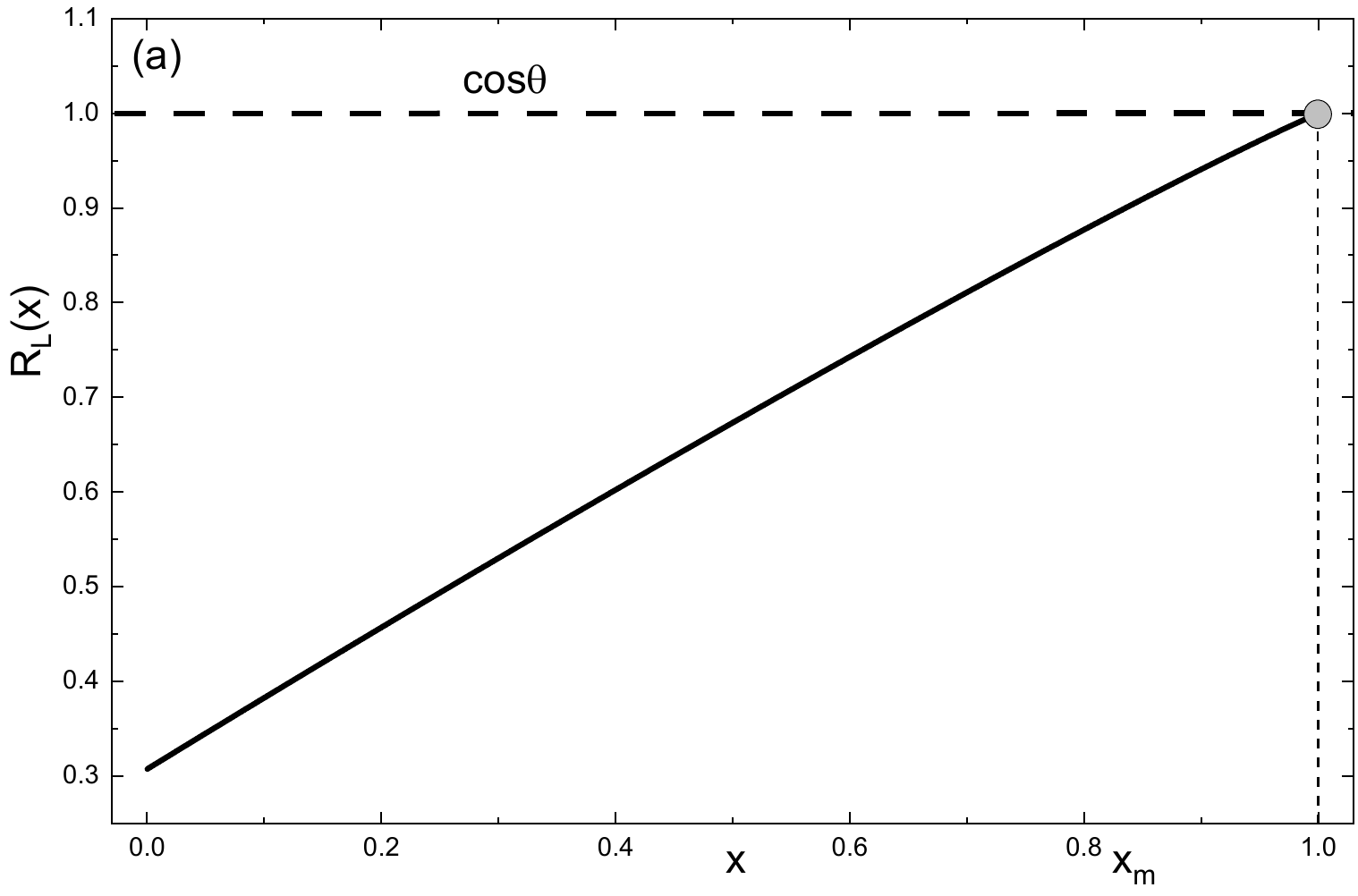}\\
	\includegraphics[width=\linewidth]{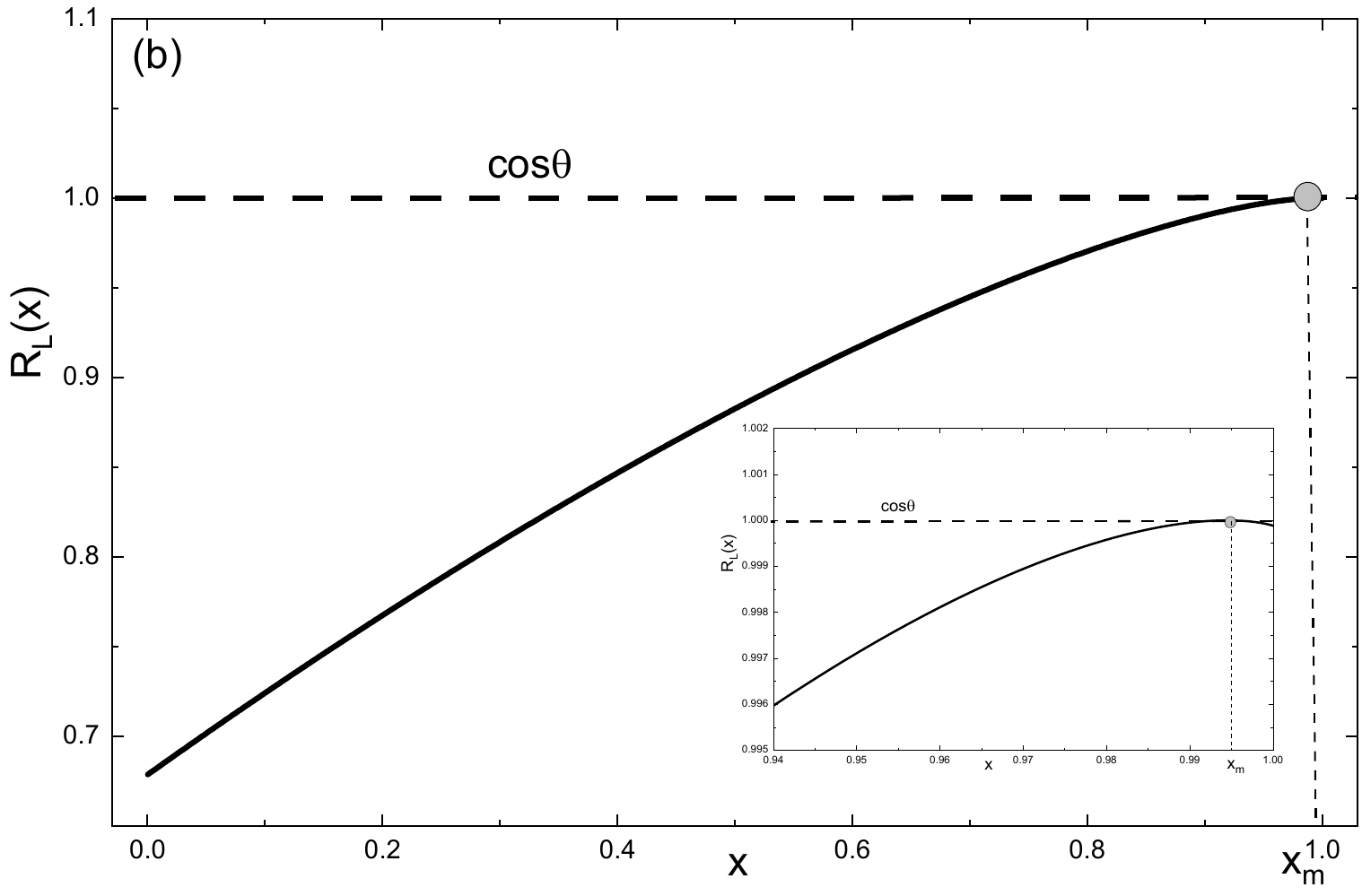}\\
	\includegraphics[width=\linewidth]{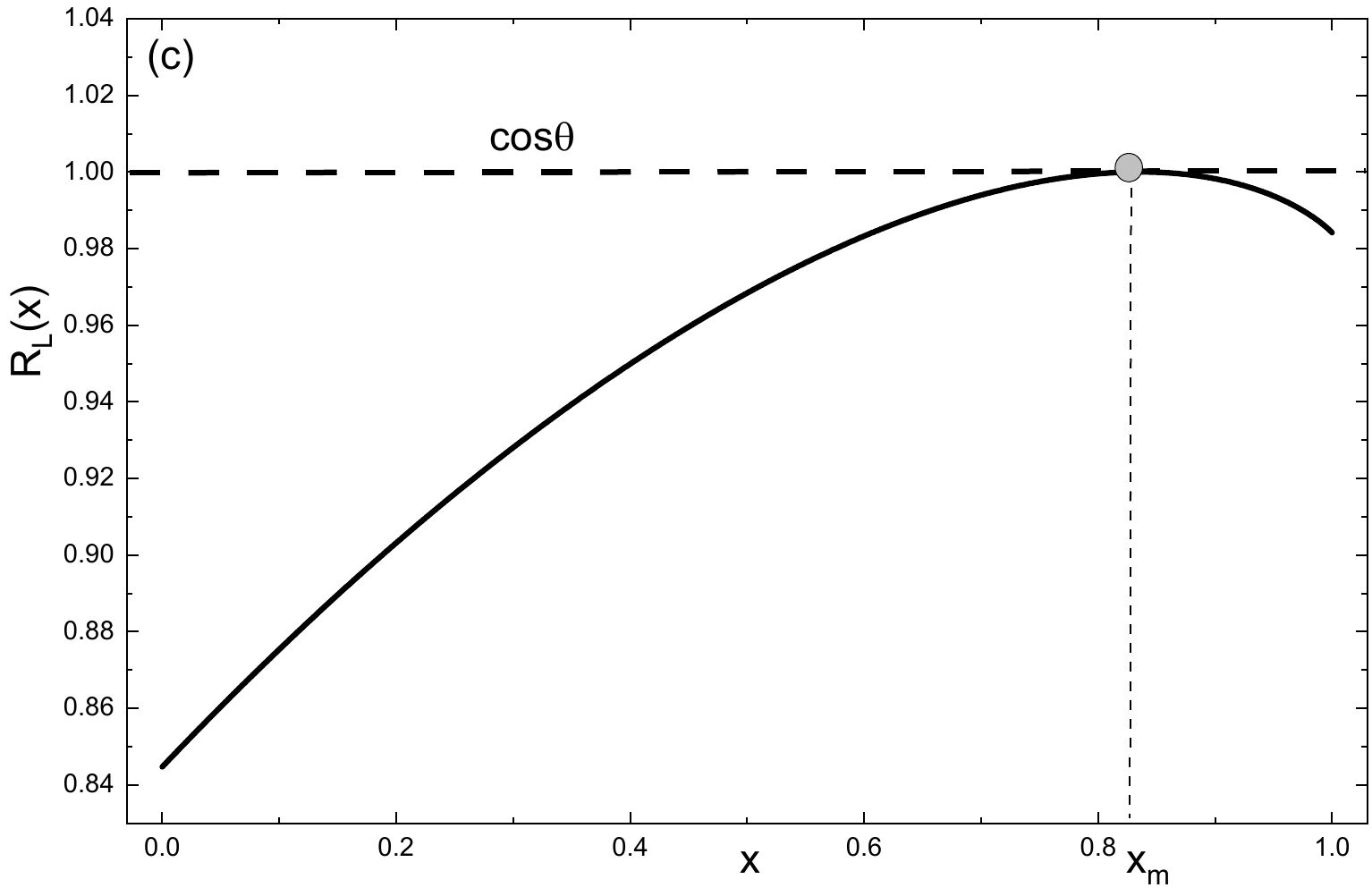}%
	\caption{Illustrative graphical construction of the lower boundary $L_{\min}$ for type-I bridging according to Eq.~(\ref{eq:type1_lower_general}) for (a)
		$\delta/H=0.2$, (b) $\delta/H=0.6$, and (c) $\delta/H=0.8$. Panel (a) corresponds to the endpoint regime described by
		condition~(\ref{eq:type1_endpoint_explicit}), while panel (c) corresponds to the interior saddle-node bifurcation of $R_L(x)$ determined by the tangency
		condition~(\ref{eq:type1_saddle_node}). The intermediate case (b) lies close to the  shift value at which the two regimes smoothly connect. All results are
		shown for $\theta=0$. } \label{fig:R}
\end{figure}

\begin{figure}[!htb]
	\includegraphics[width=\linewidth]{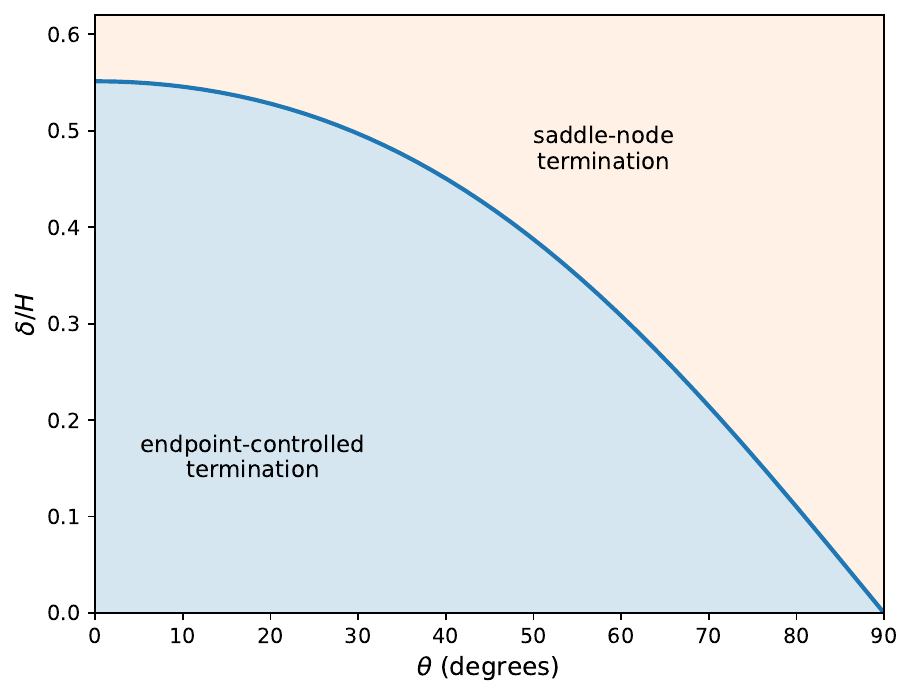}%
\caption{Regime map showing the mechanism controlling the lower existence boundary of type-I bridging in the $(\theta,\delta/H)$ plane. The solid curve is given by Eq.~(\ref{eq:type1_changeover}). Below the curve, the type-I branch terminates at the endpoint of the physically admissible solution interval, whereas above it the branch terminates through an interior saddle-node bifurcation.}  \label{map}
\end{figure}

\subsection{Lower existence boundary of type-I bridging}\label{lower_exist}

In addition to the saturation boundary discussed above, the fully pinned type-I solution possesses a lower existence  boundary at a finite slit width. This feature is specific to systems with shifted walls, since for $\delta=0$ the type-I branch extends continuously to $L\to0$. It should be emphasized that this lower boundary does not represent an equilibrium transition between the two bridging morphologies, but rather the termination  of the type-I solution branch, including its metastable continuation.

Recalling the definitions  $x=\cos\phi$ and $D=\sqrt{L^2+\delta^2}$, the implicit equation for type-I bridging can be written as
\begin{equation}
	R_L(x)=\cos\theta,
	\label{eq:type1_R}
\end{equation}
where
\begin{equation}
	R_L(x)=\frac{L}{D}x+\frac{D}{2H}F(x),
	\label{RL_gen}
\end{equation}
with $x\in(0,1\rangle$ and $F(x)$ defined by \eqref{eq:F_x}. For fixed $\delta$, $H$, and $\theta$, physical solutions correspond to intersections of $R_L(x)$ with the horizontal line $\cos\theta$. The minimum slit width $L_{\min}$ at which such an intersection exists is therefore determined by
\begin{equation}
	\max_{x\in(0,1\rangle}R_{L_{\min}}(x)=\cos\theta.
	\label{eq:type1_lower_general}
\end{equation}

Depending on the  shift, condition~\eqref{eq:type1_lower_general} can be realized in two distinct ways. For sufficiently large  shift, the maximum occurs at an interior point $x=x_m\in(0,1)$. The solution branch then terminates through a regular saddle-node bifurcation, and $L_{\min}$ and $x_m$ are determined simultaneously by
\begin{equation}
	R_{L_{\min}}(x_m)=\cos\theta,
	\qquad
	\left.\frac{\partial R_L}{\partial x}\right|_{L=L_{\min},\,x=x_m}=0.
	\label{eq:type1_saddle_node}
\end{equation}
These conditions may be written explicitly as
\begin{equation}
	\begin{aligned}
		\frac{L_{\min}}{D_{\min}}x_m+\frac{D_{\min}}{2H}F(x_m)&=\cos\theta,\\
		\frac{L_{\min}}{D_{\min}}+\frac{D_{\min}}{2H}F'(x_m)&=0,
	\end{aligned}
	\label{eq:type1_saddle_node_explicit}
\end{equation}
where $D_{\min}=\sqrt{L_{\min}^2+\delta^2}$.

For smaller  shift, $R_L(x)$ is monotonic over the admissible interval and its maximum is attained at the endpoint $x=1$, corresponding to $\phi=0$. The lower boundary is then controlled by the endpoint of the physically admissible solution interval and satisfies
\begin{equation}
	R_{L_{\min}}(1)=\cos\theta.
	\label{eq:type1_endpoint}
\end{equation}
Since $F(1)=\pi/2$, this condition becomes
\begin{equation}
	\frac{L_{\min}}{D_{\min}}+\frac{\pi D_{\min}}{4H}
	=\cos\theta.
	\label{eq:type1_endpoint_explicit}
\end{equation}

The changeover $(L_b,\delta_b)$ between the endpoint and saddle-node regimes occurs when the interior maximum reaches $x=1$.  Defining
$D_b=\sqrt{L_b^2+\delta_b^2}$, we obtain
\begin{equation}
	\left.\frac{\partial R_L}{\partial x}\right|_{L=L_b,\,\delta=\delta_b,\,x=1}=0,
\end{equation}
or
\begin{equation}
	\frac{L_b}{D_b}=\frac{\pi D_b}{4H},
\end{equation}
which together with Eq.~\eqref{eq:type1_endpoint_explicit} gives 
\begin{equation}
	\frac{L_b}{H}=\frac{\cos^2\theta}{\pi},
	\qquad
	\frac{\delta_b}{H}=\frac{\cos\theta}{\pi}\sqrt{4-\cos^2\theta}.
	\label{eq:type1_changeover}
\end{equation}
	 Thus, the lower existence boundary of type-I bridging is controlled by the endpoint for $\delta<\delta_b$ and by the saddle-node bifurcation for $\delta>\delta_b$. For complete wetting, Eq.~(\ref{eq:type1_changeover}) reduces to $L_b/H=1/\pi$ and $\delta_b/H=\sqrt{3}/\pi$. More generally, the second relation in Eq.~(\ref{eq:type1_changeover}) determines the boundary between the two termination mechanisms as a function of the contact angle. This is shown in Fig.~\ref{map} where, below the curve, the type-I branch terminates at the endpoint of the physically admissible interval, whereas above it the branch terminates through an interior saddle-node bifurcation.

The two mechanisms are illustrated explicitly for $\theta=0$ in Fig.~\ref{fig:R}, while their domains in the $(\theta,\delta/H)$ plane are summarized in Fig.~\ref{map}.

\subsection{Limiting behaviour of type-II bridging}

In contrast to the fully pinned type-I bridging, the type-II bridging does not exhibit an interior saddle-node bifurcation. Its upper boundary is reached either when the free contact line arrives at the edge of the wettable patch, $d=H$, so that the partially pinned configuration becomes identical to the type-I morphology, or when the meniscus becomes planar at bulk saturation. The former condition defines the type-I--type-II crossover which will be discussed in Sec.~IV~A, whereas the latter corresponds to the type-II branch of the triple-point boundary,
$L_2^*(\delta)=(H-\delta)\cot\theta$,
derived in Sec.~III~A. For complete wetting, the type-II saturation branch is absent, and the upper boundary is always determined by $d=H$.

At the opposite end of its range, the type-II branch has no finite lower existence boundary within the macroscopic description. We therefore examine its behaviour as $L\to0$ at fixed shift, $0\leq\delta<H$. For fixed $\delta<H$, Eq.~(\ref{eq:type2_d}) gives $d\to H-\delta>0$, and hence $L/d\to0$.  Eq.~\eqref{eq:type2_angle}  therefore requires its right-hand side to diverge, which, for $0<\theta<\pi/2$, implies $\theta_e\to\theta$. The apparent alternative $\theta_e\to\pi-\theta$ is excluded because in this limit the right-hand side  of Eq.~\eqref{eq:type2_angle} converges to $\sec\theta\csc\theta$, which is finite.\\

\noindent\textbf{(a) Partial wetting:}
For $0<\theta<\pi/2$, it follows from \eqref{eq:type2_angle}
\begin{equation}
	\theta_e-\theta\sim
	\frac{\sin2\theta+\pi-2\theta}
	{2(H-\delta)\sin\theta\cos\theta}\,L,\qquad L\to0,
	\label{eq:type2_partial_angle}
\end{equation}
showing that $\theta_e$  approaches the Young angle linearly (see Appendix A for details). The wetted length satisfies
\begin{equation}
	d=H-\delta+{\cal{O}}(L^2),
	\qquad L\to0,
	\label{eq:type2_partial_d}
\end{equation}
so that, in the narrow-slit limit, the bridge wets essentially the  overlap $H-\delta$ of the opposing wettable patches, with the meniscus geometry producing only a higher-order correction to the position of the free contact line.

Using Eq.~\eqref{eq:type2_kelvin}, the transition pressure has the expansion 
\begin{equation}
	\delta p=\frac{2\gamma\cos\theta}{L}-
	\frac{\gamma\left(\sin2\theta+\pi-2\theta\right)}
	{2(H-\delta)\cos\theta}+{\cal{O}}(L),
	\label{eq:type2_partial_pressure}
\end{equation}
which has a simple interpretation. 
The leading term is the standard Kelvin result for a homogeneous slit with contact angle $\theta$, as expected  in the narrow-slit limit. Its dominance ensures that in this limit the transition is never preempted by global condensation.  The second term is the leading finite-patch correction, which is negative and therefore shifts the transition towards bulk saturation.\\

\noindent\textbf{(b) Complete wetting:}
For $\theta=0$, the preceding linear expansion becomes singular and the limiting behaviour is thus nonanalytic; in this case, $\theta_e$ vanishes as
\begin{equation}
	\theta_e\sim
	\sqrt{\frac{\pi L}{H-\delta}},
	\qquad L\to0,
	\label{eq:type2_complete_angle}
\end{equation}
as shown in Appendix A. 
The wetted length therefore approaches its limiting value as
\begin{equation}
	d=H-\delta+{\cal{O}}(L^{3/2}),
	\qquad L\to0,
	\label{eq:type2_complete_d}
\end{equation}
which is slower than the ${\cal{O}}(L^2)$ approach found for partial wetting. 
Despite the nonanalytic $L^{1/2}$ behaviour of the edge contact angle, substitution into Eq.~\eqref{eq:type2_kelvin} gives
$\delta p=2\gamma/L-\pi\gamma/[2(H-\delta)]+{\cal{O}}(L)$,
which is precisely the $\theta\to0$ limit of the partial-wetting result~\eqref{eq:type2_partial_pressure}.

\section{Bridging crossover and phase behaviour}

Having established the existence boundaries and limiting behaviour of the two bridging states, we now determine how they connect and which type governs the equilibrium bridging transition.  The resulting crossover line, together with the triple-point boundary and the lower existence boundary of the type-I branch, determines the phase behaviour in the $(L,\delta)$ plane.

\subsection{Crossover between type-I and type-II bridging}

The distinction between the two bridging states is determined by the position of the free contact line. In the type-II regime, the bridge wets only a portion $d < H$ of each wettable patch.  As the slit width $L$ is increased at fixed  shift, the extent of the wetted region along the walls grows continuously until the point $L=L_\times$ is reached. At this point, the free end of the meniscus touches the edge of the patch,
i.e. $d=H$, $\theta_e'=\theta$, and $\theta_e=\theta+2\alpha$.

The curve $L_\times(\delta)$ thus defines the locus of the continuous crossover between type-I and type-II bridging. It is determined by
\begin{equation}
	\frac{L_\times}{H}= \frac{\sin 2\phi \sin 2\alpha}{\sin 2\phi+\pi-2\phi}, \label{L_cross}
\end{equation}
with $\phi=\theta+\alpha$. Note that Eq.~(\ref{L_cross}) does not provide an explicit expression for $L_\times$, since the right-hand side depends on
$L$ through the overhang angle $\alpha$.

The crossover line $L_\times(\delta)$ terminates at the point $(\delta_\times^*,L_\times^*)$ previously obtained in Eq.~\eqref{eq:triple_intersection}. Indeed, its endpoint corresponds to $\phi=\pi/2$, for which the menisci are planar and Eq.~\eqref{L_cross} gives $L_\times^*=H\sin2\theta/2$, together with $\delta_\times^*=H\cos^2\theta$.

The resulting equilibrium regimes are therefore as follows. For $\delta<\delta_\times^*$, the equilibrium bridging transition is of type II for $L<L_\times(\delta)$ and of type I for $L>L_\times(\delta)$; the latter, however,  may continue metastably below the crossover line until its lower existence boundary $L_{\min}(\delta)$ is reached. For $\delta>\delta_\times^*$, the type-I morphology is no longer accessible and type-II bridging persists up to the saturation boundary $L_2^*(\delta)$. 

\begin{figure}[!htb]
	\centering
	\includegraphics[width=0.95\columnwidth]{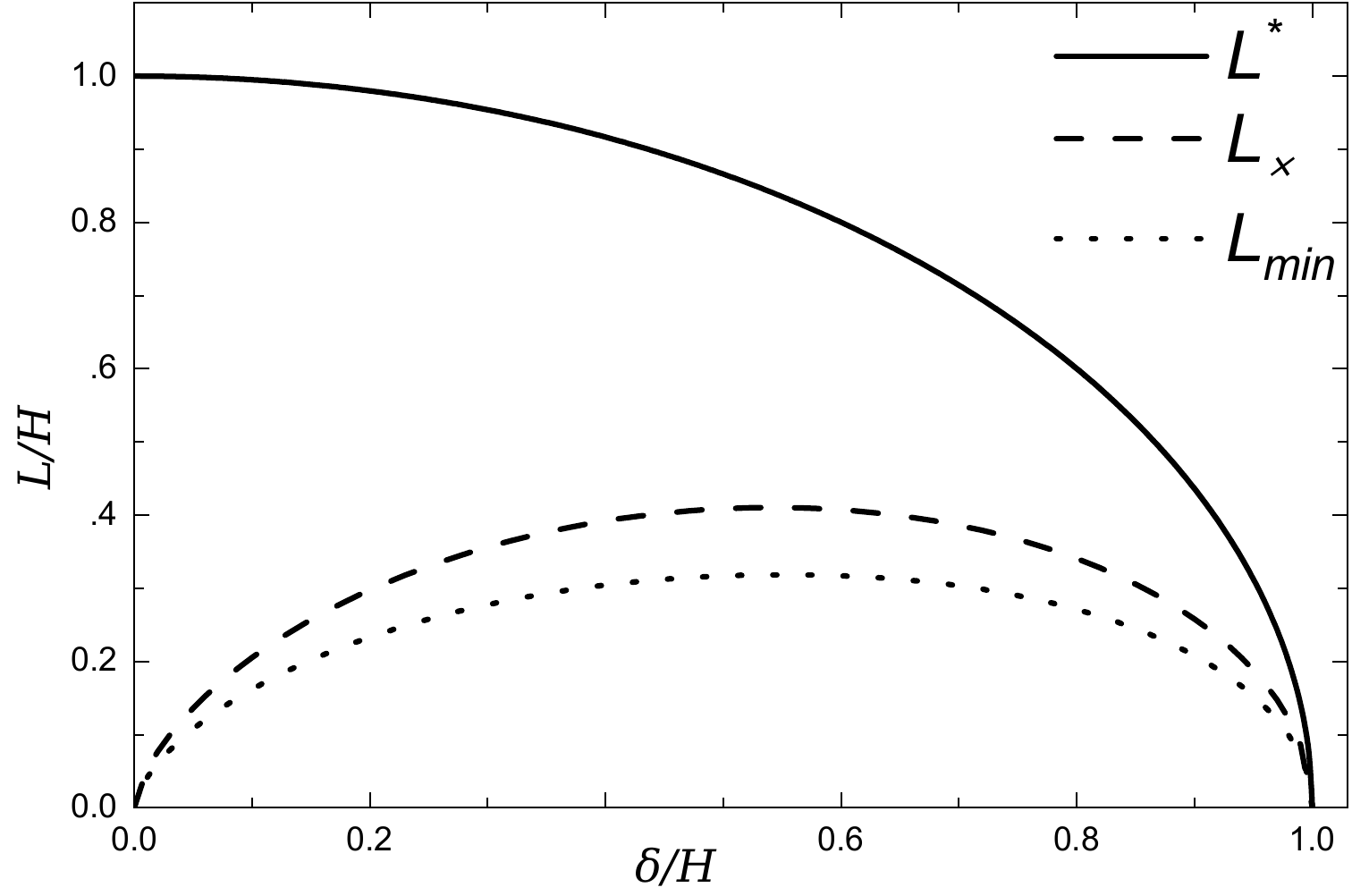}
	
	\smallskip
	(a) $\theta=0$
	
	\medskip
	
	\includegraphics[width=0.95\columnwidth]{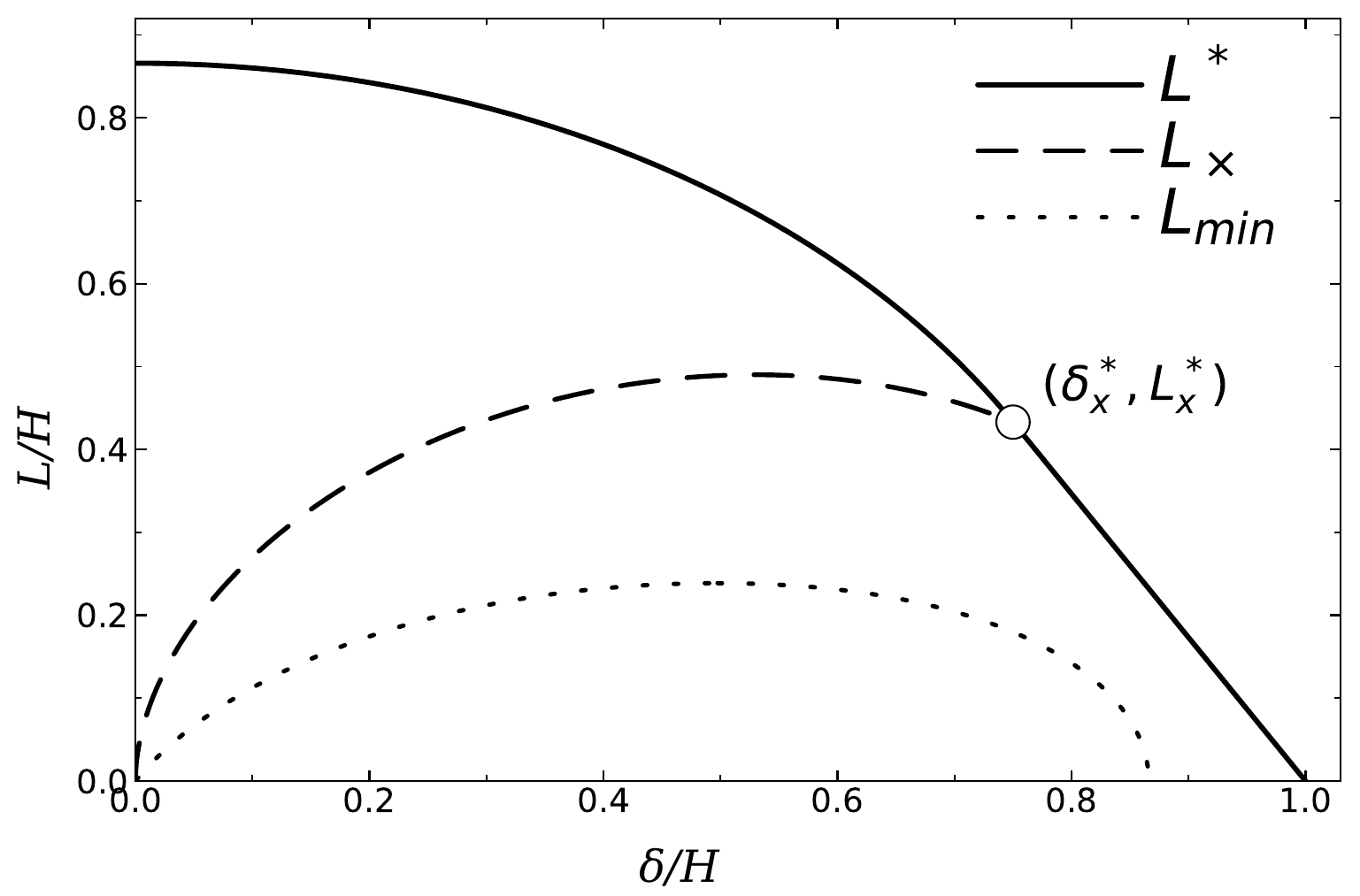}
	
	\smallskip
	(b) $\theta=\pi/6$
	
	\medskip
	
	\includegraphics[width=0.95\columnwidth]{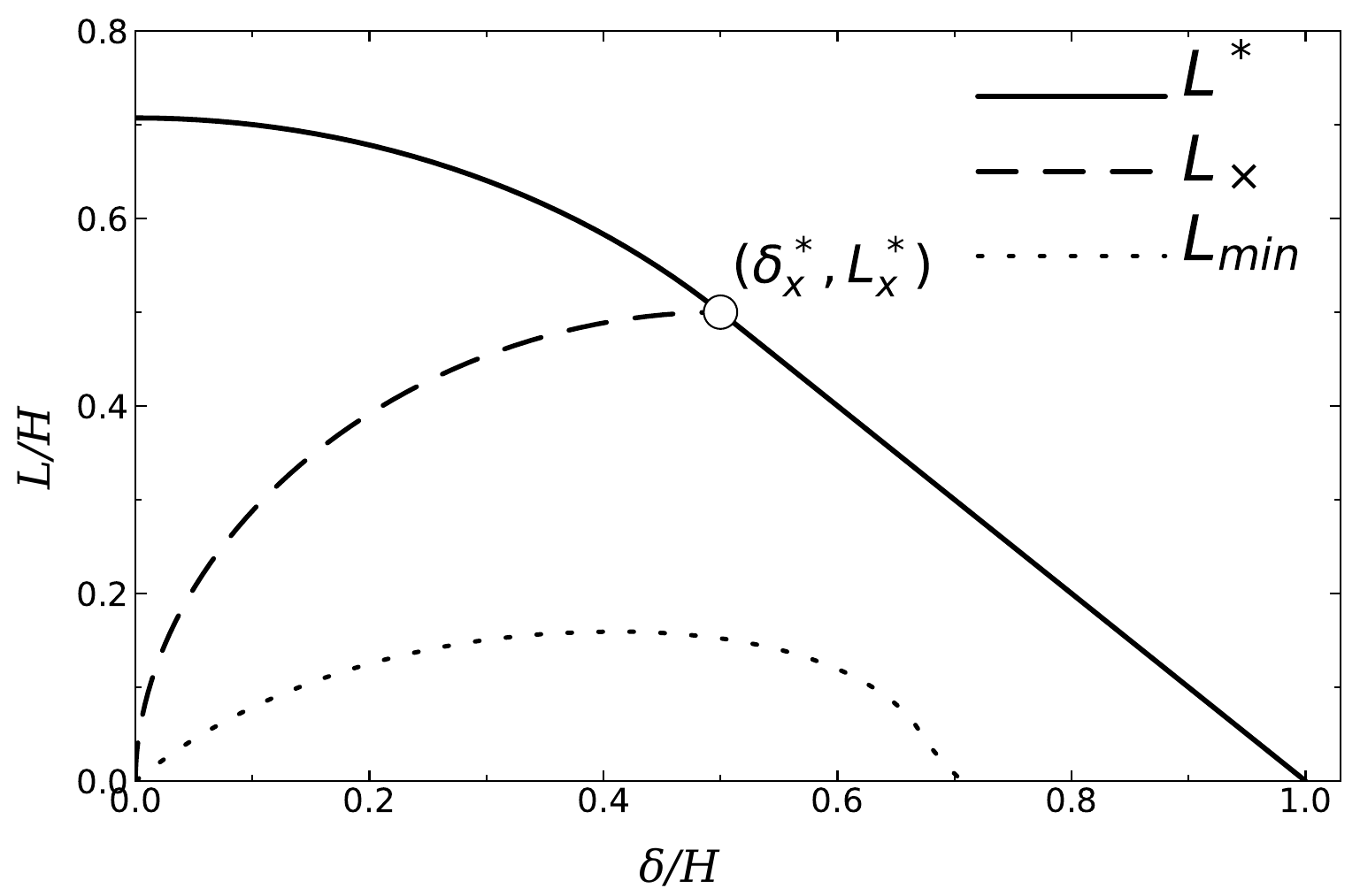}
	
	\smallskip
	(c) $\theta=\pi/4$

\caption{Phase diagrams in the $(\delta/H,L/H)$ plane for (a) $\theta=0$, (b) $\theta=\pi/6$, and (c) $\theta=\pi/4$. The solid curve $L^*(\delta)$ is the triple-point boundary separating stable bridging from global condensation. For partial wetting, it comprises circular type-I and linear type-II branches meeting at $(\delta_\times^*,L_\times^*)$. The dashed curve $L_\times(\delta)$ separates equilibrium type-I and type-II bridging, while the dotted curve $L_{\min}(\delta)$ marks the lower existence boundary of the type-I solution. For $\theta<\pi/4$, the nonmonotonic crossover line permits the reentrant sequence type I $\to$ type II $\to$ type I as $\delta$ increases at fixed $L$; panel (c) shows the threshold case at which this reentrance disappears.}\label{pd}
\end{figure}

\subsection{Phase behaviour}

The crossover between type-I and type-II bridging is illustrated in Fig.~\ref{pd} for three illustrative values of $\theta$ giving rise to qualitatively distinct phase behaviour. In addition to the crossover line $L_\times(\delta)$ separating the two bridging regimes, we also show the triple-point curve $L^*(\delta)$, which separates the domain of bridging transitions from global condensation. For completeness, the curve $L_{\rm min}(\delta)$, specifying the minimal slit width allowing for type-I bridging, is also included. It, of course, lies below $L_\times(\delta)$, i.e. entirely within the region where type-II bridging occurs.


Consider first a vertical path at fixed shift. In the aligned limit, $\delta=0$, type-II bridging is absent and the transition is of type I throughout the bridging domain. For $0<\delta<\delta_\times^*$, increasing the slit width from the narrow-slit limit first gives a type-II transition. At $L=L_\times(\delta)$, the free contact line reaches the edge of the wettable patch and the morphology crosses continuously into type I. The type-I transition then persists up to the circular triple-point branch $L_1^*(\delta)$, where the menisci become planar and local bridging is preempted by global condensation. The corresponding sequence of  equilibrium condensed states coexisting with the gas-like state is therefore a type-II bridge $\to$ a type-I bridge $\to$ the globally condensed state, where the arrows denote increasing $L$.

For $\delta>\delta_\times^*$, the type-I morphology is no longer physically accessible. Type-II bridging then persists throughout the bridging domain and terminates on the linear triple-point branch $L_2^*(\delta)$, giving a type-II bridging $\to$ global condensation.
For complete wetting, $\theta=0$, one has $\delta_\times^*=H$, so that the latter scenario is absent for all $\delta<H$.

For fixed-$L$ paths, several scenarios are possible depending on $L$ and $\theta$. Consider first moderately wet walls,
$\theta<\theta_{\rm max}$, where $\theta_{\rm max}=\pi/4$ (see Appendix~B). In this case, the curve $L_\times(\delta)$ develops an interior maximum $(\delta_\times^{\rm max},L_\times^{\rm max})$, corresponding to $\phi=\phi_*$, where $\phi_*(\theta)$ is determined implicitly by (cf. Appendix~B)
\begin{eqnarray}\label{phi_ast}
	&&2\sin(4\phi_\ast-2\theta)\big(\sin 2\phi_\ast+\pi-2\phi_\ast\big)+\\
	&&+4\sin^2\phi_\ast\sin 2\phi_\ast\sin\big[2(\phi_\ast-\theta)\big]=0\,,\nonumber
\end{eqnarray}
which follows from the stationarity condition of $L_\times(\delta)$.

Along a horizontal line $L=\mathrm{const.}$, three distinct scenarios may occur as $\delta$ increases from zero to the appropriate triple-point boundary:

\begin{enumerate}
	\item $L_\times^{\rm max}<L<L^*(0)$: the system remains in the type-I bridging regime for all admissible $\delta$ and terminates on the type-I triple-point branch.
		
	\item $L_\times^*<L<L_\times^{\max}$: the system exhibits reentrant behaviour, passing through type I $\to$ type II $\to$ type I before terminating on the type-I triple-point branch.	
	
	\item $L<L_\times^*$: the bridging changes from type-I to type-II upon crossing $L_\times(\delta)$ up to the type-II triple-point branch $\delta_2^*(L)=H-L\tan\theta$.
	
\end{enumerate}

Of the three phase diagrams shown in Fig.~6, only the case $\theta=\pi/6$ permits all three fixed-$L$ scenarios. For complete wetting, $\theta=0$, one has $L_\times^*=0$, so that the third scenario is absent. At $\theta=\pi/4$, the interior maximum of $L_\times(\delta)$ coincides with its endpoint on the triple-point boundary, so that $L_\times^{\max}=L_\times^*$ and the reentrant regime disappears. Reentrant behaviour is therefore possible only for $\theta<\pi/4$.

 \subsection{Lateral solvation force}

The relative shift $\delta$ provides an additional geometric variable and therefore has a conjugate generalized force, in analogy with the usual solvation force conjugate to the wall separation $L$ \cite{Evans1990}. We define the lateral solvation force per unit depth as
\begin{equation}
	f_\delta=-\left(\frac{\partial\Omega}{\partial\delta}
	\right)_{L,\mu,T,}
\end{equation}
where $\Omega$ denotes the excess grand potential relative to the gas-like state. With this convention, $f_\delta<0$ corresponds to a restoring force tending to reduce the shift. The external force required to maintain the walls at fixed positive $\delta$ is therefore $f_{\rm ext}=-f_\delta$.

For a type-I bridge, the $\delta$ dependence of the grand potential enters through the two menisci. Introducing
$D=\sqrt{L^2+\delta^2}=2R\cos\phi$,
the contribution of a single meniscus can be written, using Eqs.~(\ref{ell}) and (\ref{S}), as
\bb
\Omega_m=\gamma\ell-\delta p\,S
=\frac{\gamma R}{2}\left(\pi-2\phi+\sin2\phi\right).
\ee
At fixed $L$, $\mu$, and $T$, the Laplace radius $R=\gamma/\delta p$ is fixed, and differentiation gives
\bb
\frac{\partial\Omega_m}{\partial D}=\gamma\sin\phi.
\ee
Since there are two menisci and $\partial D/\partial\delta=\delta/D=\sin\alpha$, the lateral force is
\begin{equation}
	f_\delta^{\rm I}=-2\gamma\sin\phi\,\sin\alpha.
	\label{forceI}
\end{equation}
Thus, for $\delta>0$, the bridge exerts a restoring force tending to bring the two patterns back into alignment. Equivalently, the external holding force is
\begin{equation}
	f_{\rm ext}^{\rm I}=2\gamma\sin\phi\,\sin\alpha.
\end{equation}
Along the type-I branch of the triple-point line, where $\phi=\pi/2$, this reduces to
\begin{equation}
	f_{\rm ext}^{\rm I,*}=2\gamma\sin\alpha.
\end{equation}

For a type-II bridge, the excess grand potential relative to the gas-like state is given by the left hand side of Eq.~(\ref{eq:type2_balance})
At fixed $L$, $\mu$, and $T$, the Laplace radius $R$ is fixed and Eq.~(\ref{eq:type2_geometry}) then fixes $\theta_e$, whereas Eq.~(\ref{eq:type2_d}) gives
$\frac{\partial d}{\partial\delta}=-1$.
It follows that
\bb
\frac{\partial\Omega_{\rm II}}{\partial\delta}
=-\delta pL+2\gamma\cos\theta.
\ee
Using Eq.~(\ref{eq:type2_kelvin}), we obtain
\begin{equation}
	f_\delta^{\rm II}=-\gamma\left(\cos\theta-\cos\theta_e\right),
	\label{forceII}
\end{equation}
or, equivalently,
\begin{equation}
	f_{\rm ext}^{\rm II}=\gamma\left(\cos\theta-\cos\theta_e\right).
\end{equation}
Since $\theta_e>\theta$ on the physical type-II branch, this force is again restoring.

The lateral force is continuous at the type-I--type-II crossover. Indeed, at the crossover $\phi=\theta+\alpha$ and $\theta_e=\theta+2\alpha$, so that
\bb
\gamma\left[\cos\theta-\cos(\theta+2\alpha)\right]
=2\gamma\sin(\theta+\alpha)\sin\alpha,
\ee
and hence
$f_{\rm ext}^{\rm I}=f_{\rm ext}^{\rm II}$.
Thus, the continuous morphological crossover is accompanied by a continuous mechanical response. In the narrow-slit limit of type-II bridging, $\theta_e\to\theta$, and therefore $f_{\rm ext}^{\rm II}\to0$.

\section{Conclusion}

In this work we have investigated liquid-gas bridging transitions in chemically patterned slit pores whose confining walls are laterally displaced relative to one another. Although lateral shift does not modify the condition for global capillary condensation, it
profoundly alters the structure and stability of liquid bridges formed between opposing wettable regions. In particular, shift generates  two
distinct types of bridging transitions, characterized by different pinning conditions of the bounding menisci, and gives rise to a morphology crossover and reentrant
behaviour that are absent in the symmetrically aligned system.\\

The main results can be summarized as follows:

\begin{enumerate}
	\item   We identified two distinct types of bridging transition:  (i) type-I bridging, in which case both ends of each meniscus are pinned  at the edges of the wettable patches, and (ii) type-II bridging, in which case one end is pinned, while the other is free and meets the wall at the Young contact angle. Thus,  shift qualitatively changes the admissible bridge morphologies and also their ranges of stability.
	
	\item Starting from the meniscus geometry and a macroscopic free-energy balance, we derived generalized Kelvin equations for both types of bridging. These equations determine the transition pressure and the corresponding edge contact angle in terms of the slit width, shift, patch length, and wettability, and reduce to the known modified Kelvin equation in the  aligned limit.

	\item We determined the upper boundary $L^{*}(\delta)$ of the bridging domain, at which the menisci become planar and the gas-like, bridged, and liquid-like states coexist at bulk saturation.  This boundary consists of type-I and type-II branches that join smoothly. Exact asymptotic relations were obtained near both branches.  In particular,  for the type-I branch approached at fixed  shift, the angular amplitude is universal and the pressure amplitude is independent of  shift.

	\item We determined the lower existence boundary $L_{\min}(\delta)$ of fully pinned type-I bridging. Depending on the  shift, this boundary is controlled either by the endpoint of the physically admissible solution interval or by an interior saddle-node bifurcation. These two mechanisms join continuously and delimit the range of existence of the type-I morphology, including its metastable continuation. In contrast, the type-II branch has no finite lower existence boundary within the macroscopic theory and persists down to the narrow-slit limit. We obtained its exact asymptotic behaviour: the edge contact angle approaches the Young angle as $L^{1/2}$ for complete wetting and linearly in $L$ for partial wetting.

	\item The equilibrium type-I and type-II morphologies are separated by a continuous crossover line $L_\times(\delta)$, whose endpoint on the triple-point boundary was obtained analytically. For $\theta<\pi/4$, this line is nonmonotonic and permits the reentrant sequence type I $\to$ type II $\to$ type I as the  shift is increased at fixed slit width. Reentrance disappears for $\theta\geq\pi/4$.

  \item  We derived the lateral solvation force conjugate to the relative wall shift. For both bridge morphologies this force is restoring. The corresponding external holding force is $f_{\rm ext}^{\rm I}=2\gamma\sin\phi\,\sin\alpha$ for type-I bridging and $f_{\rm ext}^{\rm II}=\gamma(\cos\theta-\cos\theta_e)$ for type-II bridging. The force is continuous across the type-I--type-II crossover and vanishes in the narrow-slit type-II limit.
\end{enumerate}

Beyond the specific geometry studied here, these results have broader implications for the description of capillary condensation in confined systems. The Kelvin equations derived in this work show explicitly how finite lateral extent, contact-line pinning, and relative wall displacement modify capillary coexistence. They also provide a basis for extending effective finite-slit mappings previously developed for corrugated confinements \cite{Malijevsky2024, Malijevsky2024a}. Within this mapping, the local surface geometry  determines the effective slit parameters, while the finite-size capillary theory determines the onset and location of bridging. An important implication of the present work is that this mapping can now be extended to asymmetric confinements.

 It is also interesting to show explicitly how the present results generalize beyond the neutral, equal-width pattern considered here. Let the more and less wettable surface domains have widths $H_1$ and $H_2$ and Young contact angles $\theta_1$ and $\theta_2$, respectively. The Cassie angle is then
	\bb
	\cos\theta_C=\frac{H_1\cos\theta_1+H_2\cos\theta_2}{H_1+H_2}.
	\ee
	For bridges localized on the more wettable domains, the local type-I and type-II coexistence equations retain the same structure as those derived above, with $H$ and $\theta$ replaced by $H_1$ and $\theta_1$. What changes is their competition with global condensation. The upper stability boundary remains a triple-point line, at which the gas-like, locally bridged, and globally condensed states coexist, but global condensation now occurs at the generally nonzero Kelvin-Cassie pressure as given by Eq.~(\ref{kelvin_gl}).

In the general non-neutral case, the menisci along the triple-point line are generally curved, since global condensation occurs at a nonzero Kelvin-Cassie pressure. The two branches of this line are modified in different ways. For the type-I branch, equality of the local transition pressure with the Kelvin-Cassie pressure gives
\begin{equation}
	\cos(\theta_e^*-\alpha)\cos\alpha=\cos\theta_C .
	\label{gen_typeI}
\end{equation}
Together with the type-I coexistence equation, Eq.~(\ref{thetae}), with $H$ and $\theta$ replaced by $H_1$ and $\theta_1$, Eq.~(\ref{gen_typeI}) determines the corresponding branch of the triple-point line implicitly. The simple circular form of Eq.~(\ref{eq:type1_triple}) is recovered for $\theta_C=\pi/2$.

For type-II bridging, the corresponding equality of the local transition pressure and the Kelvin-Cassie pressure gives
\begin{equation}
	\cos\theta_e^*=2\cos\theta_C-\cos\theta_1 .
	\label{gen_typeII_angle}
\end{equation}

Hence the limiting edge contact angle is fixed entirely by the surface parameters and is no longer generally equal to $\pi-\theta_1$. To determine the corresponding triple-point branch, we define
\begin{equation}
	Q\equiv
	\frac{\sin(\theta_1+\theta_e^*)+\pi-\theta_1-\theta_e^*}
	{\cos^2\theta_1-\cos^2\theta_e^*},
	\label{gen_Q}
\end{equation}
with  $Q=1/(\sin\theta_1\cos\theta_1)$ for $\theta_e^*=\pi-\theta_1$. Using the generalized forms of Eqs.~(\ref{eq:type2_d}) and (\ref{eq:type2_angle}),
\bb
d=H_1-\delta+L\tan\left(\frac{\theta_e^*-\theta_1}{2}\right),
\qquad
\frac{d}{L}=Q,
\ee
we obtain
\begin{equation}
	L_2^*(\delta)=
	\frac{H_1-\delta}
	{Q-\tan\left[(\theta_e^*-\theta_1)/2\right]}.
	\label{gen_typeII}
\end{equation}
Thus, the type-II part of the triple-point boundary remains linear in $H_1-\delta$, with slope
\begin{equation}
	\frac{dL_2^*}{d\delta}=-\left\{
	Q-\tan\left[\frac{\theta_e^*-\theta_1}{2}\right]
	\right\}^{-1}.
	\label{gen_typeII_slope}
\end{equation}
In the neutral equal-width limit, $\theta_C=\pi/2$ and $\theta_e^*=\pi-\theta_1$. Using the limiting value of $Q$ given above, Eq.~(\ref{gen_typeII}) reduces to
$L_2^*(\delta)=(H_1-\delta)\cot\theta_1$,
recovering Eq.~(\ref{eq:type2_triple}).

Thus, unequal patch widths and non-complementary wettabilities do not alter the basic distinction between fully and partially pinned bridge morphologies, nor the local mechanism of their continuous crossover. However, they do affect the competition between local bridging and global condensation. In the general case, global condensation is shifted away from bulk saturation, so that the menisci along the triple-point line are generally curved. The type-I branch is no longer generally circular, whereas the type-II branch remains linear but acquires a modified slope determined by $H_1$, $H_2$, $\theta_1$, and $\theta_2$ through the Cassie angle.

The present treatment is based on a macroscopic sharp-interface description with ideal chemical boundaries and translational invariance along the patch direction. At molecular scales, line tension \cite{INDEKEU1994,Indekeu2011}, contact-angle hysteresis \cite{Joanny1984}, and interfacial fluctuations \cite{Lipowsky1987,Dietrich1988,Belardinelli2016} may shift the predicted phase boundaries and round the transitions. A systematic exploration of the more general parameter space outlined above provides a natural direction for future work. Further extensions include relaxing strict periodicity and considering chemically disordered or quasiperiodic substrates. In such systems, incommensurate lateral length scales may generate a hierarchy of effective finite slits and a cascade of local condensation transitions. It would also be interesting to extend the theory to fully three-dimensional patterning and to investigate fluctuation-induced rounding, line-tension effects, and the kinetics of meniscus depinning.

\appendix
\section{$L\to0$ asymptotics of type-II bridging}

Equation~\eqref{eq:type2_angle} may be written as
\begin{equation}
	\cos\theta-\cos\theta_e
	=
	\frac{B(\theta,\theta_e)}
	{\cos\theta+\cos\theta_e}\frac{L}{d},
	\label{eq:app_type2_balance}
\end{equation}
where
\begin{equation}
	B(\theta,\theta_e)
	=
	\sin(\theta+\theta_e)+\pi-\theta-\theta_e.
\end{equation}
As shown in Sec.~III~D,  Eq.~\eqref{eq:app_type2_balance} implies $\theta_e\to\theta$ as $L\to0$.

\begin{itemize}
	
\item $\theta>0$
	
For $\theta>0$, let $\Delta=\theta_e-\theta$. As $L\to0$, one has $\Delta\to0$ and
\[
\cos\theta-\cos(\theta+\Delta)
=
\sin\theta\,\Delta+\mathcal O(\Delta^2),
\]
\[
\cos\theta+\cos\theta_e
=
2\cos\theta+\mathcal O(\Delta),
\]
\[
B(\theta,\theta_e)
=
\sin2\theta+\pi-2\theta+\mathcal O(\Delta),
\]
and
\[
d=H-\delta+\mathcal O(L\Delta),
\]
where $d$ is given by Eq.~\eqref{eq:type2_d}. Retaining the leading terms in Eq.~\eqref{eq:app_type2_balance} gives
\begin{equation}
	\theta_e-\theta
	\sim
	\frac{\sin2\theta+\pi-2\theta}
	{2(H-\delta)\sin\theta\cos\theta}L,
	\qquad
	L\to0.
\end{equation}

\item $\theta=0$

For $\theta=0$, Eq.~\eqref{eq:type2_angle} reduces to
\begin{equation}
	\frac dL
	=
	\frac{\sin\theta_e+\pi-\theta_e}
	{\sin^2\theta_e}.
\end{equation}
As $\theta_e\to0$,
\bb
d=H-\delta+\mathcal O(L\theta_e),
\ee
and hence
\bb
\theta_e^2=
\frac{\pi L}{H-\delta}+\mathcal O(L^2).
\ee
Therefore,
\begin{equation}
	\theta_e\sim
	\sqrt{\frac{\pi L}{H-\delta}},
	\qquad
	L\to0.
\end{equation}

\end{itemize}

\section{Derivation of Eq.~(\ref{phi_ast}) and $\theta_{\rm max}=\pi/4$}

We are looking for a stationary point of the curve $L_{\times}(\delta)$
 \bb
\lambda(\phi)\equiv \frac{L_\times}{H}=\frac{\sin2\phi\sin2\alpha}{\sin2\phi+\pi-2\phi}\,,\label{eq:Lphi}
 \ee
satisfying
 \bb
\frac{d\lambda}{d\delta}=0\Leftrightarrow \frac{d\lambda}{d\phi}=0\,. \label{eq:dLdphi0}
 \ee
Writing $\lambda(\phi)=\frac{N(\phi)}{D(\phi)}$ with $N(\phi)=\sin2\phi\sin\big(2(\phi-\theta)\big)$ and $D(\phi)=\sin2\phi+\pi-2\phi$, the stationarity is
obtained from the condition $N'(\phi)D(\phi)-N(\phi)D'(\phi)=0$, which leads to Eq.~(\ref{phi_ast}).

For increasing $\theta$, the interior maximum disappears when it is pushed to the endpoint $\phi\to \pi/2^{-}$. To determine the maximal contact
angle $\theta_{\rm max}$ allowing for the interior maximum,  we examine the endpoint slope $d\lambda/d\phi$. Let $\phi=\frac{\pi}{2}-\varepsilon$ with
$\varepsilon\to0$. The expansion of Eq.~(\ref{eq:Lphi}) yields
\begin{equation}
\lambda(\phi) = \frac{1}{2}\sin(2\theta)+\varepsilon\cos(2\theta)+{\cal{O}}(\varepsilon^2), \label{eq:end_expansion}
\end{equation}
hence
 \bb
\frac{d\lambda}{d\phi}=-\cos(2\theta)+{\cal{O}}(\varepsilon)\,. \label{eq:der_end}
 \ee
The threshold value $\theta_{\max}$ is determined by the condition that the endpoint ceases to be approached with negative slope in $\phi$,
i.e.$\lim_{\phi\to\pi/2^-}d\lambda/d\phi=0$. From Eq.~\eqref{eq:der_end} we obtain
 \bb
\cos(2\theta_{\max})=0 \quad\Longrightarrow\quad \theta_{\max}=\frac{\pi}{4}\,.
 \ee

\end{document}